\documentclass{article}
\usepackage{xurl}
\usepackage{eso-pic}
\usepackage{graphicx}
\usepackage[hidelinks]{hyperref}
\usepackage[normalem]{ulem}
\usepackage{pdflscape}

\title{Verifiable Software Development \& Operations}
\author{
\begin{tabular}{c}
Takaaki Higashi, Kai Otsuki\\[0.4em]
NTT DOCOMO\\
Tokyo, Japan\\[0.4em]
\texttt{takaaki.higashi.fs@nttdocomo.com}\\
\texttt{kai.ootsuki.su@nttdocomo.com}
\end{tabular}
}

\date{October 2026}

\begin{document}
\AddToShipoutPictureFG*{%
  \AtPageUpperLeft{%
    \hspace*{16.2cm}%
    \raisebox{-1.4cm}{%
      \includegraphics[width=4.5cm]{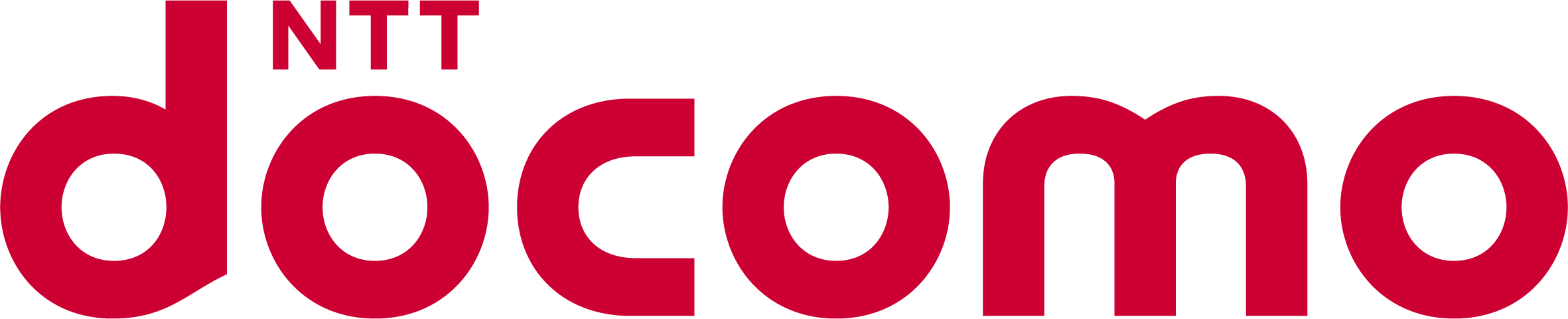}
    }%
  }%
}

\maketitle

\section{Introduction}
AI technology has spread rapidly across the business world and has become an indispensable foundation for many corporate activities. 
Software development processes for commercial services are no longer exceptions, as AI increasingly replaces tasks traditionally performed by humans.
Specifically, coding and code review, once primarily the responsibility of human engineers, are increasingly being assisted and automated by AI, with some now being performed autonomously~\cite{githubcopilot2022,jimenez2024swe,anderson2026ai}.
However, given the inherent uncertainty of AI-generated artifacts, human validation remains essential even as the volume of AI-generated development artifacts continues to grow~\cite{peng2023copilot,dakhel2023github}.
As AI adoption is expected to continue to expand due to its benefits, conventional software development processes that assume human judgment alone can ensure quality and safety must be reconsidered.
\par
``Trust'' fundamentally underpins decision-making in conventional software development and operations.
Organizations have never been able to fully verify every aspect of software development, including the quality of code reviews and the safety of third-party libraries.
Consequently, releases and operational decisions have ultimately relied on trust in the people and organizations involved in software development and operations.
However, as AI becomes an active participant in software development, an increasing portion of the development process becomes difficult to verify directly.
AI-generated code introduces greater opacity into the code generation process, the extent of human review, and the dependencies and risks embedded in software artifacts. 
Organizations are required to place greater trust in AI when making release and operational decisions.
\par
What matters in the AI-era software development and operations is not to eliminate trust, but to minimize the extent to which development and operations rely on it. 
This requires embedding verifiability directly into the development and operations processes so that AI involvement can be verified rather than trusted. 
Specifically, information describing who performed each action, which AI systems were used, the decisions and actions taken, and the supporting evidence should be recorded in a verifiable form. 
Technologies such as Decentralized Identifier (DID)~\cite{sporny2022did} and Verifiable Credential (VC)~\cite{sporny2025vc} provide an important foundation for this approach. 
Furthermore, integrating these technologies with Continuous Integration and Continuous Delivery/Deployment (CI/CD) pipelines and policy engines makes ``Verifiability'' programmable within software development and operations workflows, laying the foundation for a redefined software development model in the AI era.
\par
\begin{figure}
    \centering
    \includegraphics[width=\linewidth]{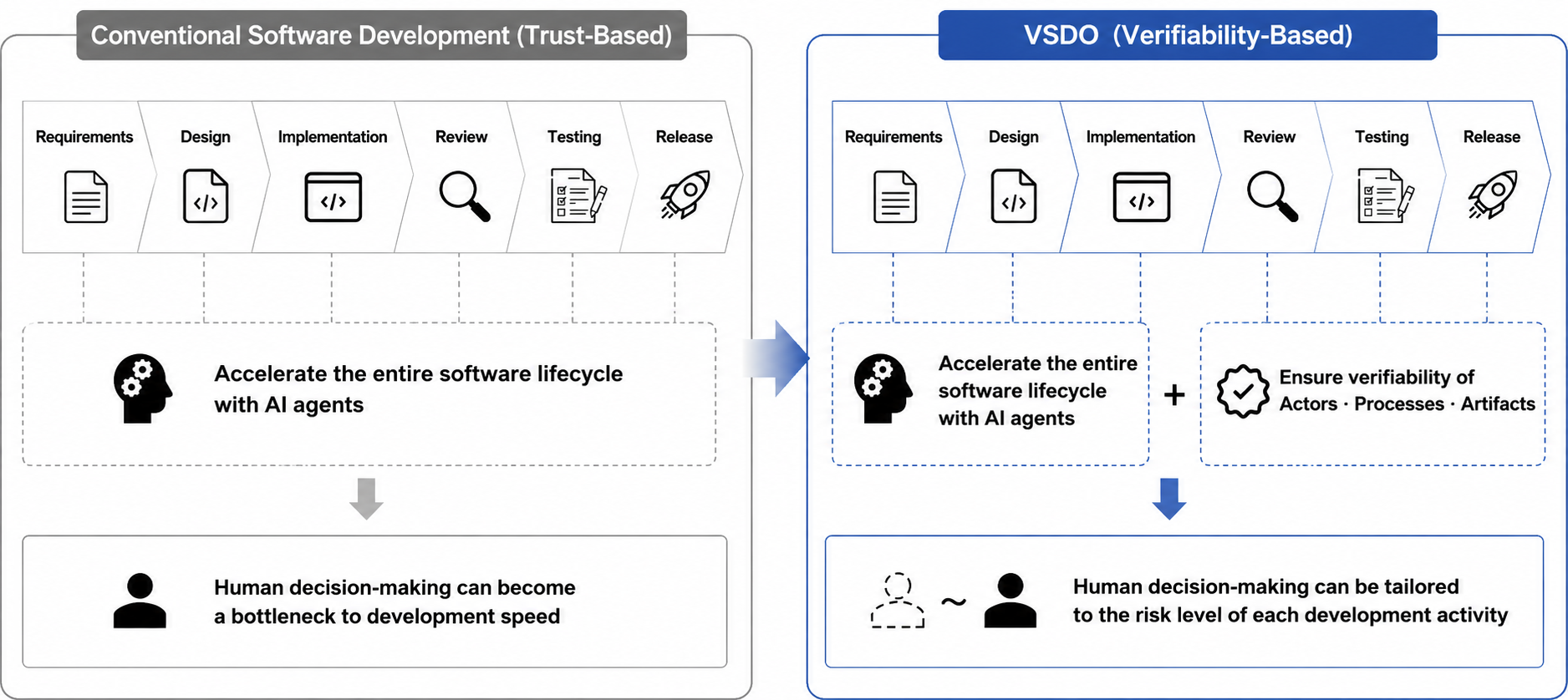}
    \caption{Comparison of trust-based and verifiability-based approaches}
    \label{fig:concept}
\end{figure}

In this paper, we propose Verifiable Software Development and Operations (VSDO), a new design philosophy for software development and operations in the AI era. Figure~\ref{fig:concept} presents an overview of VSDO.
In conventional commercial software development, quality and safety have been ensured through human decision-making at every stage, from requirement definition to release~\cite{iso12207,nist800218}.
Each stage functions as a quality gate, allowing only validated artifacts to proceed to the next stage and ensuring the quality of the software as a whole.
While current AI adoption is primarily centered on coding, the AI-Driven Development Lifecycle (AI-DLC)~\cite{aidlc} proposed by AWS envisions AI being integrated across the entire software lifecycle.
Under such a development paradigm, conventional quality gates designed around human decision-making may create a structural gap with AI-driven development processes. 
This challenge is not limited to coding, but is expected to extend across the entire software lifecycle.
Although AI significantly improves productivity at each stage, maintaining conventional human review creates a development bottleneck.
In contrast, delegating decision-making entirely to AI makes it difficult to ensure software quality, safety, and accountability.
To address this challenge, VSDO does not simply replace humans with AI. 
Instead, it realizes verifiable software development by linking the actors (Who), the development process (How), and the resulting artifact (What). 
Embedding verifiability directly into the development process enables risk-based decision-making, allowing developers to focus on decisions that require human accountability rather than reviewing every change.
\par
VSDO is a design philosophy for redesigning software development and operations with verifiability as its foundation. 
This paper presents its fundamental concepts, architectural components, and practical applications.

\section{Software Development Challenges in the AI Era}
This section discusses the challenges facing software development and operations as AI adoption continues to expand. 
Since 2022, generative AI models such as ChatGPT~\cite{achiam2023gpt}, Gemini~\cite{team2023gemini} and Claude~\cite{bai2022constitutional} have advanced rapidly, significantly accelerating the adoption of AI in software development. 
AI is no longer limited to code generation, and its application has expanded throughout the software lifecycle to include code review, testing, documentation, and many other development activities. 
As a result, AI-driven software development has become an essential part of modern software engineering.
Furthermore, in some countries, the productivity gains enabled by AI have also begun to shape organizational structures and workforce allocation. 
AI is increasingly replacing implementation work and routine development tasks that were traditionally performed by engineers. 
Engineers are expected to focus less on writing code itself and more on design, decision-making, and governance while effectively leveraging AI.
\par
However, AI is not a panacea. 
The validity and safety of AI-generated artifacts cannot be fully guaranteed, and the reasoning process behind AI-generated outputs is not always transparent. 
As AI becomes deeply integrated into software development, new challenges have emerged in areas such as accountability, auditability, and software supply chain management. 
Moreover, best practices for AI adoption are still evolving, and appropriate development and operational practices vary significantly depending on the target software and organizational requirements. 
Therefore, realizing the safe and sustainable adoption of AI requires understanding not only its benefits but also its fundamental challenges. 
The following subsections discuss three key challenges facing software development and operations in the AI era.

\subsection{The Black-Box Nature of AI Models}
Large Language Model~(LLM) is composed of an enormous number of model parameters and are trained using deep learning techniques~\cite{lecun2015deep,vaswani2017attention}.
Deep learning models employ neural networks inspired by the structure of the human brain, enabling advanced pattern recognition and reasoning for applications such as natural language processing and code generation.
Unlike conventional rule-based systems, however, deep learning models do not explicitly represent their decision-making process. 
It is often difficult to fully explain why a particular output was generated or what knowledge and reasoning led to a given decision. 
This issue is commonly referred to as the ``black-box problem'' and is widely recognized as one of the fundamental challenges in AI research.
Indeed, long before the widespread adoption of LLM, Explainable AI~(XAI)~\cite{ribeiro2016should,lundberg2017unified} had already emerged as an active research area, and numerous methods have been proposed to present AI decision-making in a form that humans can understand. 
Nevertheless, achieving sufficient explainability for today's large-scale and highly complex models remains difficult, and the black-box problem continues to be an unresolved challenge.
\par
The black-box problem is also evident in software development and operations. 
Although AI-generated code and design proposals provide significant value, the process by which they are generated is not always transparent. 
In practice, it is difficult to fully explain what knowledge and reasoning led to the generated code or implementation, making it challenging to provide sufficient explanations to customers. 
As AI adoption continues to expand, organizations must increasingly base their decisions not only on AI-generated artifacts but also on trust in the AI's underlying reasoning. 
Consequently, this lack of transparency becomes a significant risk factor in AI-era software development and operations.

\subsection{Erosion of Accountability and Auditability}
With the widespread adoption of generative AI, AI is being integrated into a wide range of business processes beyond research and development~\cite{mckinsey2025stateai}. 
Organizations adopt AI for a variety of purposes, including improving productivity, reducing costs, and enhancing decision-making, while AI-generated decisions and artifacts are playing an increasingly direct role in business operations.
\par
Corporate activities require accountability for important decisions and business operations. 
Organizational decision-making and approval processes require decisions to be explainable, and ultimate responsibility remains with the individuals and organizations that deploy it, even when AI is involved.
However, the reasoning behind AI-generated decisions is not always transparent, and even AI users may be unable to adequately explain the basis of AI-generated outputs. 
As AI adoption continues to expand, ensuring the level of accountability expected of organizations becomes increasingly difficult, and organizations must also ensure auditability for external stakeholders. 
In sectors with significant social impact, such as finance, healthcare, and telecommunications, it is essential to demonstrate to customers, regulators, and auditors that services and systems have been developed and operated through appropriate processes. 
The growing involvement of AI in development processes makes it increasingly difficult to trace how decisions are made and artifacts are generated, which increases the risk that sufficient evidence for audits cannot be obtained.
\par
These challenges are particularly evident in the development and operation of software that underpins commercial services and social infrastructure. 
When failures or security incidents occur, organizations are expected to explain their causes and the measures taken to prevent recurrence. 
However, in environments where AI is deeply involved in the development process, it may no longer be possible to adequately trace how code was generated, the extent of human review, or the validity of approval processes. 
Ensuring accountability and auditability therefore requires mechanisms to record and verify not only software artifacts but also the development process itself, enabling the broader adoption of AI in these domains.

\subsection{Growing Complexity of the Software Supply Chain}
Recently, digital services are rarely built solely from in-house code. 
Most services are constructed by integrating third-party services, including SaaS and IaaS offerings~\cite{nist800218,ipa2024saas_eng}.
Software supply chains have therefore become indispensable for the rapid development and delivery of increasingly complex digital services, which makes them a key driver of digital transformation.
Consequently, the quality and safety of software products no longer depend solely on an organization's own development activities, but also on the entire software supply chain, and organizational responsibility extends beyond organizational boundaries.
\par
This trend is further accelerated by the widespread adoption of AI. 
In software development, AI-generated code and artifacts may be influenced by many factors, including the AI models used and the context provided during generation. 
However, mechanisms for systematically recording and managing such provenance information have not yet been fully established. 
As a result, organizations may use and deliver software without fully understanding not only what software is composed of, but also which actors were involved in its creation and how it was produced.
Recently, although the Software Bill of Materials (SBOM)~\cite{ntia2021sbom} has attracted attention as a means of making software components visible, conventional SBOM alone is no longer sufficient in the AI era. 
Mechanisms for managing and verifying broader provenance information beyond software artifacts are likely to become increasingly necessary.

\vspace{15pt}
This section has examined three key challenges: the black-box nature of AI, the erosion of accountability and auditability, and the growing complexity of the software supply chain.
The black-box nature of AI models prevents organizations from fully understanding the knowledge and reasoning behind AI-generated decisions, forcing them to rely on trust in the decision-making process~(How).
The erosion of accountability and auditability makes it increasingly difficult to identify who made a decision and who is ultimately responsible for its outcome, forcing organizations to rely on trust in the decision-making entities~(Who).
The growing complexity of the software supply chain makes it difficult to fully understand how software artifacts are composed and where they originate, forcing organizations to rely on trust in the software artifacts themselves~(What).
\par
The common thread underlying these three challenges is the rapid expansion of the domain that depends on trust as AI becomes increasingly pervasive. 
However, AI has become an essential foundation for dramatically improving productivity in software development and operations, and its adoption is now indispensable for maintaining competitiveness.
Not every AI-assisted decision carries the same level of risk, and the associated risk ranges from low-risk tasks, such as code completion, to high-risk decisions, such as deployment to production. 
Rather than restricting the use of AI, new mechanisms are needed to embed verifiability into development processes and minimize reliance on trust according to the level of risk.
In other words, the fundamental challenge of software development in the AI era is no longer deciding what to trust, but determining what can be verified. 
Linking actors, actions, artifacts, and the evidence that supports them into a verifiable design is expected to become an important direction for software governance in the AI-DLC era.

\section{Ensuring Verifiability in Software Development}
\begin{figure}
    \centering
    \includegraphics[width=\textwidth]{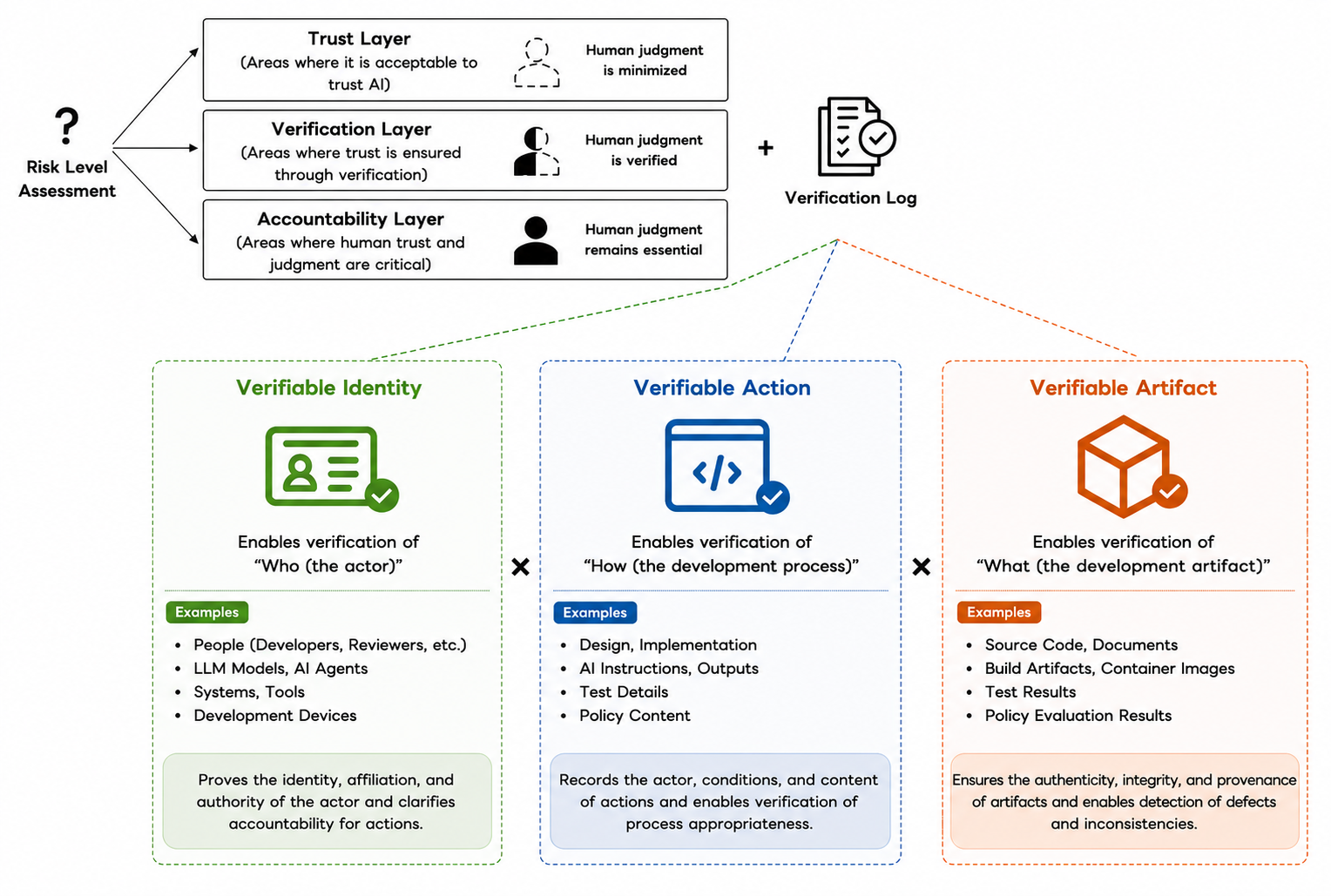}
    \caption{Verifiable development and operation model linking the Who, How, and What}
    \label{fig:overview}
\end{figure}
This section presents a new framework for software development and operations in the AI era that is built upon verifiability.
\subsection{Delegating Trust to AI}
In conventional software development, human developers and reviewers played the central role in ensuring software quality and safety, which ultimately depended on trust in their judgments and approvals. 
However, as AI agents become primary participants in the development process, it is no longer realistic for humans to directly verify every artifact and decision.
VSDO addresses this challenge by embedding verifiability directly into software development and operations processes, thereby minimizing reliance on trust. 
The novelty of VSDO lies in managing not only software artifacts but also the actors and actions behind them as verifiable evidence.
As illustrated in Fig.~\ref{fig:overview}, the framework classifies software development activities into three layers according to the degree of trust delegated to AI.

\begin{enumerate}
\item Trust Layer~(where AI may be trusted)
\item Verification Layer~(where trust is secured through verification)
\item Accountability Layer~(where humans bear final responsibility)
\end{enumerate}

\par
The first layer covers activities where the impact of AI errors is limited, such as document preparation and sample code generation. 
In this layer, AI can be used with a reasonable degree of trust, since errors are unlikely to have critical consequences.
The second layer covers activities where AI can be used provided that its outputs and decisions remain verifiable, and typical examples include code generation, review support, and release decisions. 
In this layer, organizations are required to record who performed the task, which AI system was used, what artifacts were generated, and which verification steps were completed, so that these records can be verified by third parties whenever necessary.
The third layer covers activities for which humans must retain final responsibility, including requirements definition and the approval of risks and exceptions. 
These activities may have irreversible consequences and therefore cannot currently be entrusted entirely to AI, requiring final human approval.
\par
VSDO is not intended to eliminate the third layer. 
Instead, it seeks to shift as much of the conventional trust layer as possible into the verification layer through verifiable mechanisms. 
VSDO is not intended to replace humans, but to enable them to focus on decisions for which they must ultimately take responsibility, thereby facilitating the transition from trust to verifiability in the AI-era software development and operations.

\subsection{Programmable~Verifiability}
Programmable Verifiability is a design philosophy for managing and executing verifiability in software development and operations processes in a form that can be consumed programmatically. 
In conventional software development, many activities relied on human judgment. 
However, in the AI-DLC, where AI agents become primary participants in the development process, it is no longer realistic for humans to directly verify every artifact and decision. 
VSDO embeds verifiability throughout the development lifecycle and exposes verifiable information in a form that can be consumed by CI/CD pipelines and policy engines.
\par
Programmable Verifiability goes beyond conventional audit logging. 
It embeds verifiable evidence directly into development and operations workflows so that policy engines can automate verification, release control, and other governance decisions. 
Its objective is to replace decisions that traditionally relied on trust with decisions based on verifiability. As illustrated in Fig.~\ref{fig:overview}, VSDO defines three core elements of Programmable Verifiability: Verifiable Identity, Verifiable Action, and Verifiable Artifact.

\subsubsection{Verifiable~Identity}
Verifiable Identity is the mechanism that makes the Who (actors) in software development and operations verifiable. 
In the AI-era software development, it is essential to objectively identify who performed each activity, as a wide variety of actors, including human developers, AI agents, and LLM, participate in the development process.
VSDO assigns DID to each actor and cryptographically binds its identity, roles, and authority to development activities. 
This enables third parties to verify development actors and clearly establish accountability across actions and software artifacts.

\subsubsection{Verifiable~Action}
Verifiable Action is the mechanism that makes the How (development processes) in software development and operations verifiable. 
Development activities such as design, implementation, and testing have a significant impact on the quality and safety of software artifacts. 
However, it has traditionally been difficult to consistently record and verify how these activities were performed and under what conditions. 
VSDO generates verifiable development logs by recording evidence such as instructions given to AI, test results, and compliance with defined guardrails. 
This enables third parties to verify how software artifacts were produced and trace the development process behind them.

\subsubsection{Verifiable~Artifact}
Verifiable Artifact is the mechanism that makes the What (development artifacts) in software development and operations verifiable. 
Development artifacts include source code, documentation, build outputs, and the results of testing and policy evaluation, all of which are software assets whose authenticity and provenance must be ensured.
VSDO associates each artifact with digital signatures, hashes, and verifiable information about the actors and development processes responsible for its creation. 
This enables third parties to detect tampering, verify an artifact's provenance, and verify the development process from which it originated.

\subsection{Information Sharing with Verifiable Credentials and Presentations}
\begin{figure}
    \centering
    \includegraphics[width=\textwidth]{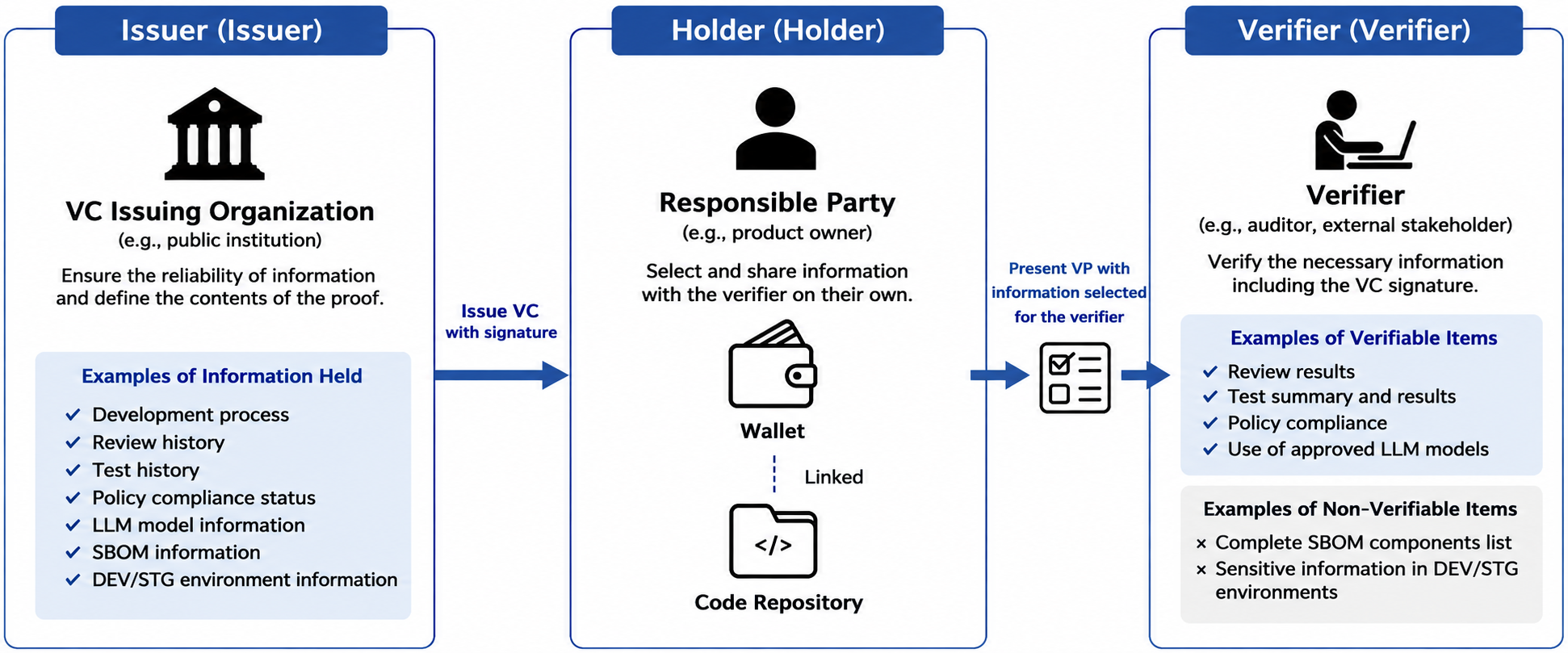}
    \caption{Selective disclosure using VP}
    \label{fig:usage}
\end{figure}
This section describes how verifiable information generated through Programmable Verifiability can be securely and verifiably shared with third parties. 
Programmable Verifiability manages the Who, How, and What of software development as verifiable information. Such information is intended not only for use within the development organization, but also for demonstrating trustworthiness to third parties through audits, customer assurance, regulatory compliance, and other verification scenarios.
However, directly disclosing development logs, SBOM, or AI prompts may expose confidential information and proprietary know-how. 
Therefore, a mechanism is required that guarantees authenticity while enabling the selective disclosure of only the information necessary for a specific purpose.
\par
VSDO addresses this challenge by leveraging VC and Verifiable Presentation (VP)~\cite{sporny2025vc}. 
As illustrated in Fig.~\ref{fig:usage}, the organization that issues VC is referred to as Issuer, the party responsible for the software artifacts as Holder, and auditors, business partners, or customers as Verifier.
Issuer digitally signs the verifiable information generated during the development process and issues it as VC. 
VC contains information supporting the trustworthiness of software artifacts, and the issued VC is securely stored in Holder's wallet as tamper-evident verifiable evidence.
When proof is requested by Verifier, Holder does not need to disclose the entire VC. 
Instead, Holder generates VP containing only the information required for verification and presents it to Verifier~\cite{sporny2025vc}.
\par
To protect privacy, VP may employ cryptographic techniques for selective disclosure and predicate proofs, one representative example being Zero-Knowledge Proof (ZKP)~\cite{goldwasser1989knowledge}. 
ZKP is a cryptographic technique that enables a party to prove the validity of a statement without revealing the underlying information. 
A typical example is age verification, where a person can prove that they are at least 18 years old without disclosing personal information such as their birth date or name.
In VSDO, VP applies the concept of proving facts without revealing the underlying information by selectively presenting only the minimum necessary information for a specific purpose.
For example, audit processes may require review status and policy compliance, whereas outsourcing contractors may require only the information necessary for quality assurance. 
Meanwhile, confidential information such as detailed SBOM contents and AI prompts can remain undisclosed.
\par
Finally, Verifier can use the cryptographic proofs contained in the VP to verify that the presented information originates from a valid VC and has not been tampered with. 
Furthermore, selective disclosure based on ZKP ensures that Verifier can access only the information intended for disclosure, without revealing any undisclosed information.
\par
VC provides the foundation for managing verifiable information, while VP provides a mechanism for securely presenting only the information required for a specific purpose. 
In particular, ZKP enables facts to be proven without revealing the underlying information. 
By integrating these technologies into the software lifecycle, VSDO establishes a software development foundation that enables third parties to cryptographically verify the authenticity of actors, actions, and artifacts while protecting confidential information.

\subsection{Example VSDO Workflow}
\begin{figure}
    \centering
    \includegraphics[width=\textwidth]{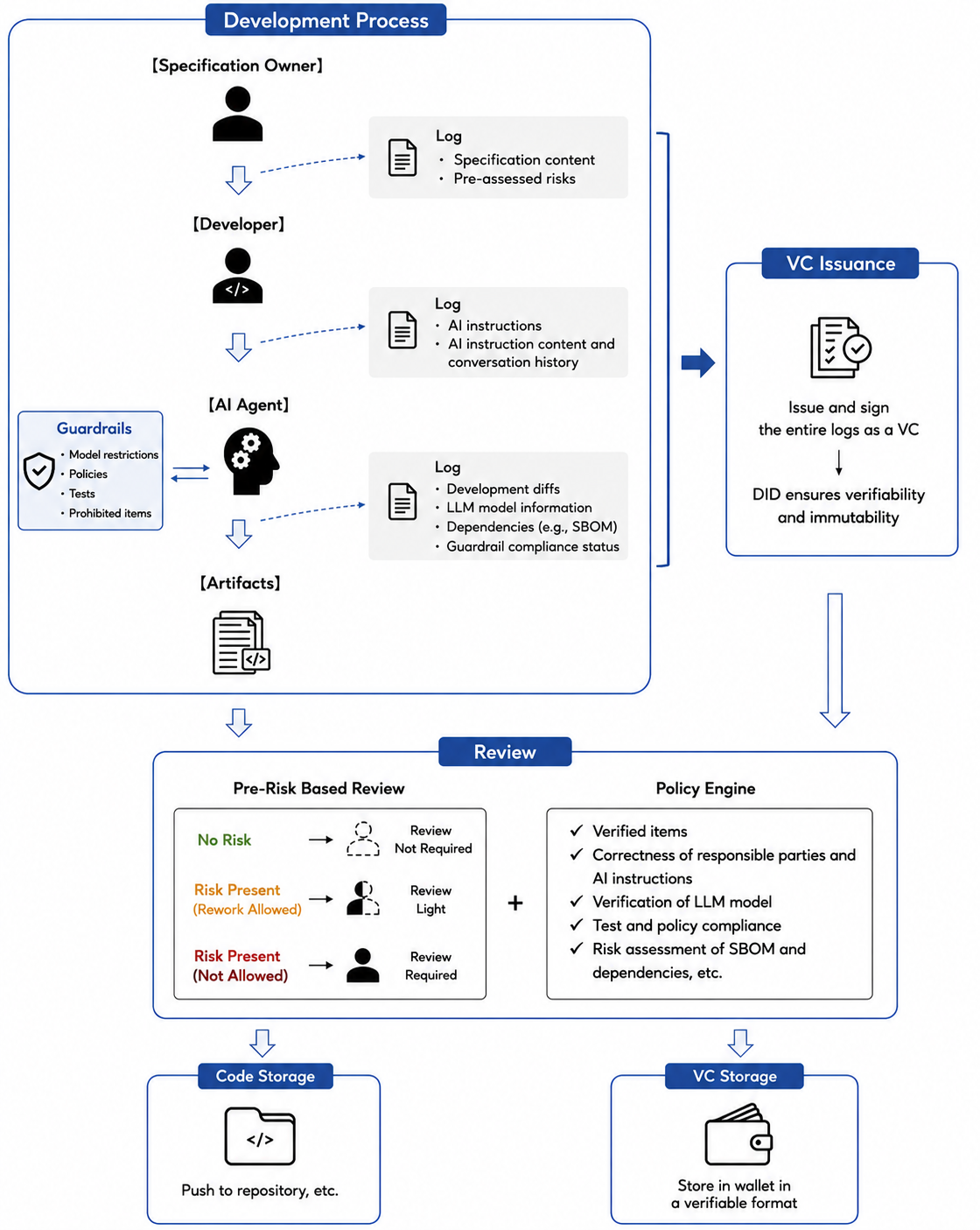}
    \caption{Example use of VSDO}
    \label{fig:example}
\end{figure}
This section presents an example of software development using VSDO. 
Figure~\ref{fig:example} illustrates a workflow in which information generated throughout the development process is managed as VC, enabling verifiability from development and review to long-term storage.
Throughout the development process, specification authors, developers, and AI agents collaboratively develop software while recording verifiable evidence at each stage. 
For example, specification authors record software specifications and the results of initial risk assessments, whereas developers record prompts provided to AI agents and interaction histories.
AI agents record generated code changes, LLM used, software dependencies such as SBOM, and the results of guardrail and policy compliance checks. 
These records provide verifiable evidence that software development complies with organizational policies from the development stage onward.
The logs generated throughout the workflow are issued and digitally signed as VC, linked to the corresponding actor's DID, and stored as cryptographically verifiable evidence.
\par
During review, both the software artifacts and the associated development evidence recorded in VC are evaluated. 
The review process is determined by the initial risk assessment: low-risk changes are approved automatically, moderate-risk changes undergo a lightweight review, and high-risk or irreversible changes require human approval. 
Furthermore, the policy engine automatically verifies the legitimacy of the responsible actor, compliance with organizational guardrails and policies, and risks associated with SBOM and software dependencies using the information recorded in VC.
\par
Artifacts that pass review and policy evaluation are committed to the code repository. 
The corresponding VC is stored in a separate wallet, allowing software artifacts and their provenance information to be managed separately with their association maintained.
As a result, VC and VP can be presented as needed during audits and incident investigations, and third parties can verify the authenticity of the development actors, development processes, and software artifacts.
VSDO manages the entire software development lifecycle as a chain of verifiable information and enables rapid AI-assisted development while preserving the auditability, accountability, and governance required for commercial software development.

\subsection{Autonomous Software Development with Verifiability}
Software development is transitioning from one-shot AI-assisted code generation to development paradigms centered on continuous AI-driven improvement. 
One representative example is Loop Engineering~\cite{osmani2026loop}, in which AI agents continuously observe the development state and repeatedly plan, implement, verify, and refine software artifacts until the development objective is achieved. 
In this paradigm, developers shift from performing individual development tasks to defining objectives, designing improvement loops, and supervising the overall development process.
\par
Realizing such an autonomous development paradigm requires a continuous improvement process driven by verifiable development evidence. 
In particular, the reliability of the evidence fed back to AI is essential, as unreliable evidence can degrade both AI decision-making and software quality. 
Verification results, including test outcomes, policy violations, and SBOM analysis results, serve as feedback for subsequent development iterations. 
AI continuously improves the development process by leveraging these records together with historical development evidence. 
However, if the authenticity of the context provided to AI cannot be guaranteed, AI may learn from or rely on incorrect information or tampered evidence, compromising the reliability of the improvement loop.
To address this challenge, VSDO maintains the actors (Who), development processes (How), and development artifacts (What) as verifiable evidence and guarantees the authenticity of that evidence through VC so that AI can utilize only trustworthy and untampered evidence as development context.
The verifiability provided by VSDO serves not only as a foundation for auditing and compliance, but also as reliable feedback for continuous AI-driven improvement. 
This helps ensure the trustworthiness of autonomous software development.
\par
Autonomous software development should initially focus on low-risk development tasks, with critical decisions remaining under human oversight through the Verification Layer and Accountability Layer. 
As verifiable development evidence accumulates through continuous improvement, the range of development tasks that can be safely entrusted to AI without direct human involvement is expected to expand gradually. 
This paradigm can be regarded as "Verifiable Loop Engineering," for which VSDO provides the underlying foundation.

\section{Conclusion}
AI is evolving from a tool that assists software development and operations into an active participant throughout the software lifecycle. 
As software development accelerates, traditional approaches that rely on human review and organizational trust to ensure quality and safety are reaching their limits. 
The future of software development and operations lies in minimizing reliance on trust through verifiability.
\par
This paper proposes Verifiable~Software~Development~and~Operations~(VSDO) as a framework for addressing these challenges. 
VSDO records verifiable evidence for the actors~(Who), the development processes~(How), and the artifacts~(What), and cryptographically binds them together to establish a verifiable trust chain across the software lifecycle.
Based on the concept of Programmable Verifiability, VSDO integrates verifiable evidence into Continuous Integration and Continuous Delivery/Deployment~(CI/CD) pipelines and policy engines to support review and release decisions, enabling humans to focus on decisions for which they must ultimately take responsibility.
\par
Verifiable Credential (VC) and Verifiable Presentation (VP) enable development evidence to be managed with its authenticity preserved while allowing only the minimum information required for a specific purpose, such as audits or customer explanations, to be disclosed.
This enables accountability and auditability while protecting confidential information, replacing trust-based information sharing with objective proof based on verifiability. 
Verifiable evidence serves not only as the foundation for auditing and compliance, but also as reliable feedback for continuous improvement. 
As AI agents become increasingly autonomous, this capability will provide a foundation for trustworthy autonomous software development.
\par
What matters in the AI era is not to restrict the use of AI, but to establish mechanisms for continuously and objectively verifying processes in which AI is involved. 
VSDO is not a mechanism for trusting software artifacts themselves; it is a design philosophy for establishing trust by making the processes that produce them verifiable.

\bibliographystyle{unsrt}
\bibliography{ref}

\clearpage
\section*{About the Authors}
\noindent
\begin{minipage}{0.22\textwidth}
    \includegraphics[width=\linewidth]{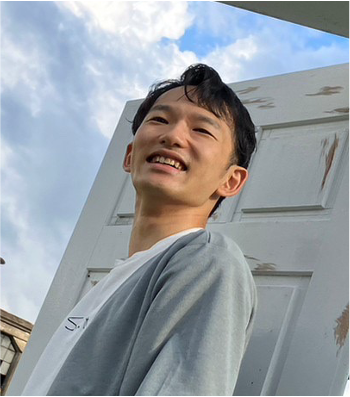}
\end{minipage}
\hfill
\begin{minipage}{0.75\textwidth}
\textbf{Takaaki Higashi}
\par
He joined NTT DOCOMO, INC. in April 2023. As a graduate student, he conducted \href{https://scholar.google.com/citations?view_op=list_works&hl=ja&user=-SOHjFAAAAAJ}{\uline{research}} in multimedia signal processing and machine/deep learning, and participated in collaborative research projects with a major infrastructure company. His research was presented at IEEE ICASSP 2021, a leading international conference in signal processing, as well as in multiple international conferences and peer-reviewed journals. In his current role, he is engaged in software engineering and product development for new business creation, while conducting research and development on digital identity and trust technologies, including DID/VC.
\end{minipage}

\vspace{2em}

\noindent
\begin{minipage}{0.22\textwidth}
    \includegraphics[width=\linewidth]{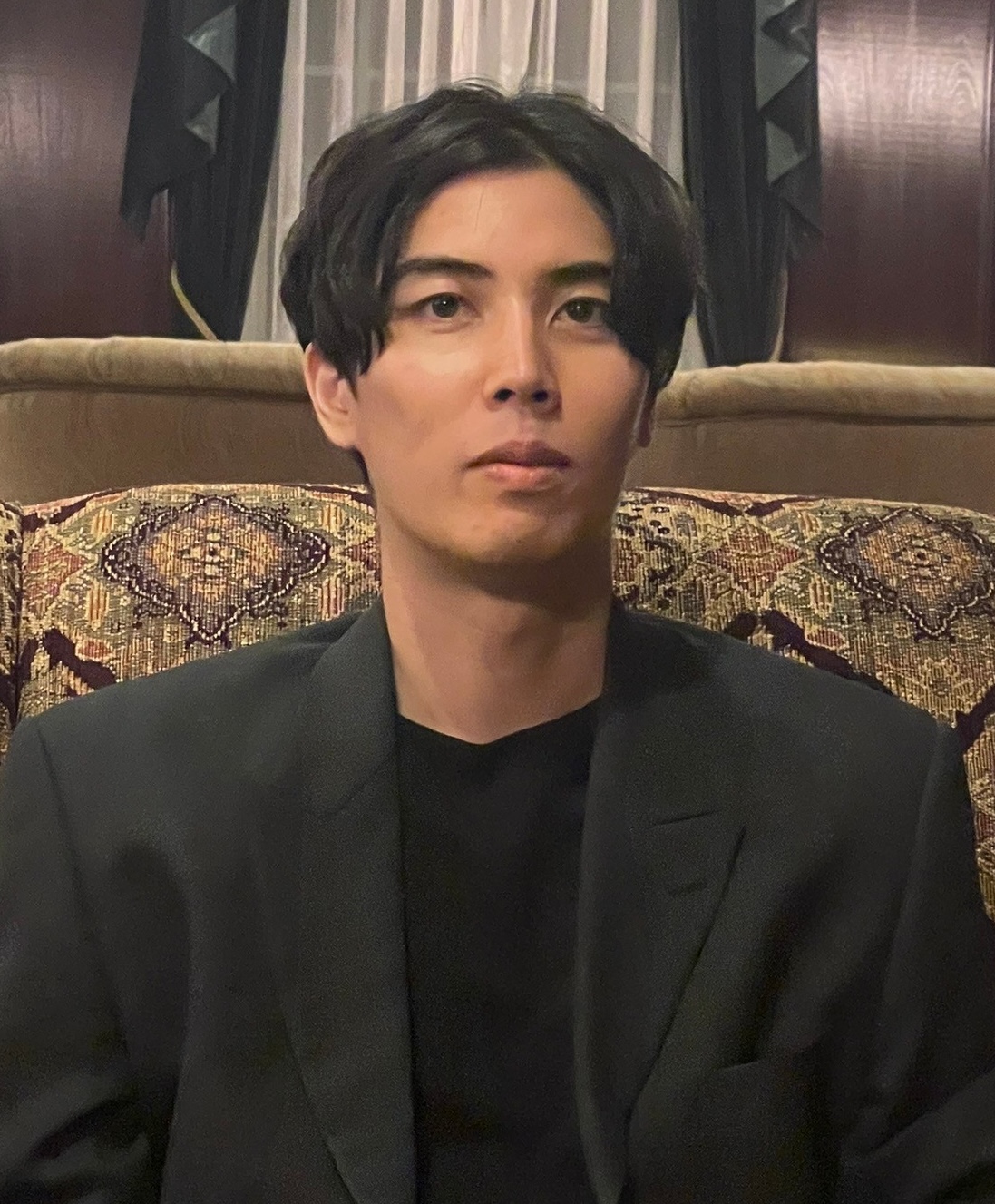}
\end{minipage}
\hfill
\begin{minipage}{0.75\textwidth}
\textbf{Kai Otsuki}
\par
He joined NTT DOCOMO, INC. in April 2021. He conducted research in the blockchain field, including contributions to Ethereum 2.0, and received the Annual Best Research Award of the Internet Architecture Workshop. He currently works on the research, development, and international standardization of digital identity and trust technologies, serving as Revocation project lead at DIF, a committer of the OpenWallet Foundation, and General Co-Chair of B4TI, an international workshop held with IEEE BCCA; he is also an author of the whitepaper "Agentic Trust Layer", co-published by Accenture, AWS, and NTT DOCOMO GLOBAL.t
\end{minipage}

\end{document}